\documentclass[journal]{IEEEtran}
\usepackage{amsmath,amsfonts}
\usepackage{array}
\usepackage{tabularx}
\usepackage[caption=false,font=normalsize,labelfont=sf,textfont=sf]{subfig}
\usepackage{textcomp}
\usepackage{stfloats}
\usepackage{graphicx}
\usepackage{booktabs}

\begin{document}

\title{Enabling the Internet of Federated Digital Twins (IoFDT): Platform and Use Case in Smart Mobility}

\author{Tao Yu, Zongdian Li, Kui Wang, Omar Hashash,
\IEEEmembership{Member,~IEEE},
Kei Sakaguchi,
\IEEEmembership{Senior Member,~IEEE},
Walid~Saad,
\IEEEmembership{Fellow,~IEEE}

\thanks{This research is funded in part by the Japan Science and Technology Agency (JST) as part of Adopting Sustainable Partnerships for Innovative Research Ecosystem (ASPIRE), Grant Number JPMJAP2517, by the Japan National Institute of Information and Communications Technology (NICT) under JUNO Grant 22404, and by the U.S. National Science Foundation under Grant CNS-2210254. (\emph{Corresponding author: Tao Yu}, e-mail: yutao@ieee.org)}
\thanks{T. Yu, Kui Wang and K. Sakaguchi are with the Department of Electrical and Electronic Engineering, Institute of Science Tokyo, Tokyo 152-8550, Japan.}
\thanks{Zongdian Li is with the State Key Laboratory of Blockchain and Data Security, Zhejiang University, Hangzhou, Zhejiang 310027, China.}
\thanks{O. Hashash and W. Saad are with Wireless@VT, Bradley Department of Electrical and Computer Engineering, Virginia Tech, Arlington, VA, 22203, USA.}

}

\markboth{}{Yu \MakeLowercase{\textit{et al.}}: Enabling the Internet of Federated Digital Twins}

\makeatletter
\def\@IEEEpubidpullup{0pt}
\makeatother
\IEEEpubid{\raisebox{-18pt}[0pt][0pt]{\copyright~2026 IEEE. Personal use of this material is permitted. Permission from IEEE must be obtained for all other uses.}}

\maketitle

\begin{abstract}
Digital twins (DTs) improve social and industrial systems but are commonly developed as customized, domain-specific applications whose infrastructure, data, models, and services are difficult to reuse across owners. This paper introduces a domain-independent, multi-layer platform that enables DT collaboration and lays the foundations for the Internet of Federated Digital Twins (IoFDT), a recent concept that connects distributed DTs to create new value. The platform supports DT deployment and lifecycle management and implements cross-DT federation as a platform operation with explicit semantics, namely typed data contracts, per-twin identity and grants, mediation of every cross-DT call, and leased direct data streams. On campus, one control plane hosts both federation types of the IoFDT concept, intersection DTs aggregated vertically into a campus traffic DT and its traffic state composed horizontally into a car-sharing route planner. In a campus trial, the mean travel time in this federated configuration was 26.7\% lower than the static-map shortest-path baseline, a gain that measures what the live traffic state is worth to the planner. Against a direct API with the same data and planner, mediation adds 38~ms at the median, serves the nominal campus load with a 99th percentile of 83.5~ms, and makes a revoked grant take effect at the next call. Governed federation thus costs under a tenth of the one-second budget for a route at the nominal load, and in exchange a twin's capability becomes reusable under enforceable control.
\end{abstract}


\section{Introduction}

Digital twins (DTs) are dynamic virtual representations of physical systems, kept aligned with their physical counterparts through continuous bidirectional communication, so that they both reflect and influence real-world state and behavior. DTs serve manufacturing, smart cities, and healthcare \cite{sv2}.

\begin{figure}[t]
\centering
\includegraphics[width=\linewidth]{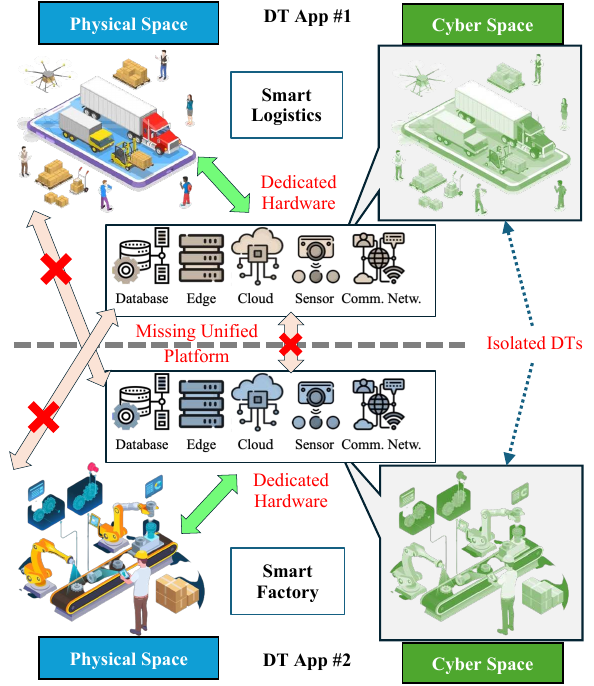}
\caption{\small Isolated DT applications in current practice. Each DT runs on its own dedicated hardware and does not share resources or exchange data with the other.}
\label{fig:sgdt}
\end{figure}

Yet DTs have not realized their full potential. Without a common platform, they are built from scratch as customized, domain-specific implementations and remain isolated in ``digital silos'' (Fig.~\ref{fig:sgdt}). This motivates the concept of \textit{Internet of Federated Digital Twins (IoFDT)}, where heterogeneous DTs hosted on a shared foundation cooperate and interoperate to create collective intelligence beyond any single DT's scope \cite{iofdt}.

However, enabling technologies for such a platform remain fragmented. Dedicated DT platforms and reference architectures are largely single-domain or monolithic \cite{dtpf1,dtpf2}, while cross-domain DT architectures focus on functional model construction and lifecycle management \cite{dtcross}. Internet of Things platforms contribute connectivity and device management \cite{iotpf1}. Digital Twin as a Service (DTaaS) supports reusable DT development and operation \cite{dtas1}, whereas the automotive architecture in \cite{fdtauto} federates vehicle, driver, and road-environment twins within one application domain. Recent work on urban DTs, drone networks, and DT-based federated learning assumes that DTs share data, models, and compute across owners \cite{cosrev,access,mnet}, and \cite{cosrev} lists control-plane budgets, multi-agency governance, and interoperability as open requirements. What remains insufficiently addressed is a common control plane that jointly manages heterogeneous resources and DT lifecycles, discovers independently operated services, mediates cross-DT data, and applies access policies across owners.

This paper builds on our earlier IoFDT conceptualization \cite{iofdt}, which introduced the concept, its vertical and horizontal interaction types, a high-level hierarchical architecture with DT, network, and computing orchestrators, and a preliminary smart mobility experiment in which locally integrated DTs supported path planning. It left open how a federation is formed and governed, that is, how twins of different owners find each other's services, agree on the data they exchange, and remain under their owners' control once connected. Here, we give federation explicit control-plane semantics, realize them in a prototype platform, and measure their cost and behavior on both interaction types.

The three contributions are as follows.

\begin{itemize}
    \item
    Reusable DT Platform Architecture: a modular, layered design whose domain-independent control plane hosts heterogeneous DTs and carries both federation types of IoFDT, vertical and horizontal, with the same mechanisms.

    \item
    Federation Semantics and Workflows: typed data contracts, per-twin identity and grants, mediation of every request-path call, leased data streams, and defined behavior after a revoked grant, a redeployed provider, or a changed schema.

    \item
    Prototype and Evaluation: a prototype platform hosting independently operated traffic-monitoring and car-sharing DT applications on a campus testbed, evaluated against a direct API, under load and change, and against operational requirements.

\end{itemize}

In the following, Section II motivates requirements through a smart mobility scenario, Section III presents the platform architecture, Section IV reports the prototype, platform measurements, campus trial, and design lessons, and Section V concludes.

\section{IoFDT Across Domains with Smart Mobility as a Representative Use Case}
\label{sec:usecase}

\subsection{IoFDT Applications Across Domains}

IoFDT envisions federations of interoperable DTs cooperating across organizational and domain boundaries, forming systems-of-systems that span multiple owners and regions while preserving data sovereignty.
In manufacturing, energy, and healthcare alike, DTs of individual assets are composed into higher-level twins, and these are further exposed as services to external stakeholders. In the words of \cite{iofdt}, the composition is vertical federation across hierarchical levels, and the exposure of services is horizontal federation among twins of similar level or function. When twins are connected pairwise, each relation is a custom integration that carries its own identity, discovery, and authorization. A control plane implements these mechanisms once and checks them on every call, so that a new relation costs a grant and, where the data types differ, a transform.

\subsection{Smart Mobility Scenario}
A campus operator contributes the physical infrastructure of roadside units (RSUs), edge, and cloud servers as a resource owner. On this infrastructure, a monitoring service provider deploys intersection DTs (IDTs) at major junctions, each on the edge server of its RSU as in our earlier work \cite{wk1}, and federates them into a campus traffic DT (CDT) that maintains a real-time view of traffic conditions. This is vertical federation. In parallel, a separate mobility service provider operates a car-sharing service DT (CSDT) that manages a fleet of connected autonomous vehicles (CAVs).
Viewed separately, CSDT plans fleet operations from a static map and vehicle-local observations, whereas CDT maintains an infrastructure-wide traffic view beyond any individual vehicle's sensing range. The platform forms a federated CSDT (F-CSDT), in which CSDT discovers CDT's traffic service, negotiates governed access, and composes this complementary capability into route planning while each owner retains control over its infrastructure, data, and services. This is horizontal federation. The scenario evolves from an isolated DT (Stage~I), to coexisting CDT and CSDT (Stage~II), and finally to their service-level federation (Stage~III).

\subsection{Requirements for an IoFDT Platform}

The smart mobility deployment yields four functional requirements. First, the platform must manage heterogeneous resources, including cloud servers, RSUs, edge servers, and in-vehicle onboard units (OBUs), in a unified way~\cite{iofdt}. Second, it must offer a common lifecycle workflow to package, deploy, and tear down applications such as CDT and CSDT without per-environment customization, supporting repeatable execution. Third, it must support cross-DT service invocation, as in F-CSDT where CSDT calls CDT's traffic service, through a declared data contract~\cite{cosrev}. Finally, it must enforce security and role separation, so that resource owners, service providers, and end users interact through authenticated, authorized interfaces while keeping control of their assets and data, with identity, authorization, audit, and revocation across owners~\cite{iofdt,cosrev}.

Four operational requirements follow from the vehicular setting. For the vehicular leg, ETSI specifies the periodic roadside-to-vehicle traffic message at 1 to 10~Hz with at most 500~ms latency \cite{etsi}. First, CDT refreshes its traffic state once per second, so the budget from request to delivered route is one period, 1~s, of which mediation may take a tenth, 100~ms. Second, the information age, that is, the age of the traffic state from which a route is computed, may reach at most two periods, 2~s. Third, a fleet of 100 vehicles requesting a route every 10~s gives a nominal load of 10 requests per second, and the platform should degrade gracefully at ten times that with a catalog of up to 100 twins. Fourth, deployment must be repeatable across hosts.

Three questions organize the evaluation. Feasibility (Q1) asks whether one control plane can host DTs of different owners and support both federation directions. Cost and scalability (Q2) ask what mediation adds over a direct API and how it behaves under load and under catalog, membership, and authorization changes. Application value and conformance (Q3) ask what the composed capability is worth to the application and whether route response and information age meet these targets. Table~\ref{tab:req} maps each requirement to its experiment and result.

\section{Architecture and Design of the IoFDT Platform}

\subsection{User Roles and Interactions in IoFDT Ecosystem}

The platform defines three user roles.

\textbf{Resource Owner (RO)}: entities providing physical assets such as edge devices, sensors, and clouds, which they register with their terms through the platform.

\textbf{Service Provider (SP)}: developers and organizations that create, deploy, and operate DT applications over a shared pool of federated resources.

\textbf{End User (EU)}: consumers of federated DT services and value-added data. Their requests are authenticated and evaluated against the application programming interface (API) permissions of the active role.

In the smart mobility case, the campus operator, the CDT and CSDT providers, and car-sharing users correspond to RO, SP, and EU. Roles define capability sets and may overlap within one entity.

\subsection{Overall Platform Architecture}

\begin{figure*}[t]
\centering
\includegraphics{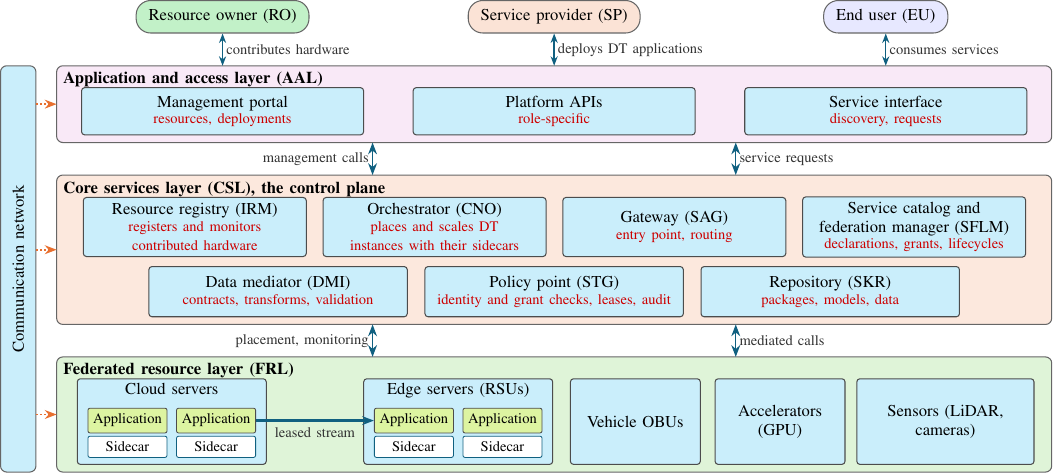}
\caption{\small Platform architecture. Resource owners, service providers, and end users work through the access layer, the seven modules of the core services layer form the domain-independent control plane, and the resource layer hosts DT instances, each an application with its sidecar, on contributed hardware over the communication network. Module titles are the names used in the text, with the acronyms of Section~III-C.}
\label{fig:sys_all}
\end{figure*}

Fig.~\ref{fig:sys_all} illustrates the three layers of the platform.

\textbf{Application and Access Layer (AAL)}: the main interface, offering role-specific portals and APIs to ROs, SPs, and EUs.

\textbf{Core Services Layer (CSL)}: the platform's core, which coordinates resources, orchestrates DT services, manages data exchange, and safeguards security through seven modules.

\textbf{Federated Resource Layer (FRL)}: aggregates heterogeneous hardware contributed by ROs, interconnected by the communication network.

By design, this control plane of modules, roles, and workflows is domain-independent. It treats resources, services, DTs, schemas, and policies as abstract objects, while domain-specific content (DT models and semantics, data schemas and transformations, QoS profiles and access technologies, physical assets) enters the platform only as configuration and DT applications running on top. A new domain can therefore reuse the same control plane without re-architecting it.

\subsection{Core Platform Modules}

\textbf{Infrastructure Resource Management (IRM)}:
IRM, the resource registry, administers heterogeneous hardware contributed by ROs and abstracts it for allocation, monitoring, and orchestration.

\textbf{Compute \& Network Orchestration (CNO)}:
CNO, the orchestrator, allocates, schedules, and scales compute resources (CPUs, memory, and GPUs) and network capacity (bandwidth, QoS) for deployed DT services. Every DT instance consists of its application and a platform helper process, its sidecar. The sidecar holds the twin's credential and fronts the application, so the application holds no platform credential, calls its partners by service name on the sidecar, and is reached only through the platform.

\textbf{Service \& API Gateway (SAG)}:
SAG, the gateway, is the secure entry point to platform functions and DT applications.

\textbf{Service Federation and Lifecycle Management (SFLM)}:
SFLM, the service catalog and federation manager, orchestrates cooperation among federated DTs and manages their lifecycles. The catalog holds what every twin declares in its package, the services it provides with their types and rates, the services it consumes with the types it expects, and its controls, the settings it lets the platform change. A federation is a named group with a coordinator and members, a set of grants, and an active profile. A grant permits one consumer twin to call one service of one provider twin. A profile is a set of grants and control settings that are activated together, so that one step switches a federation between modes of operation.

\textbf{Data Management \& Interoperability (DMI)}:
DMI, the data mediator, manages governed data exchange using registered data contracts and transformation artifacts. A contract names a type as \texttt{name@version} with its schema. For a call, equal declared and expected types pass through, and for different types DMI selects the registered transform between them, applies it record by record, and drops and counts records that fail the target schema. When several transforms are candidates, the consumer must name one, and when none is registered, the call ends with a recorded refusal. Once a twin runs behind its sidecar with an adapter to its declared type, connecting it to a further partner takes three steps, namely declaring the contract, registering a transform if the types differ, and granting access, and neither side's code changes.

\begin{figure*}[t]
\centering
\includegraphics{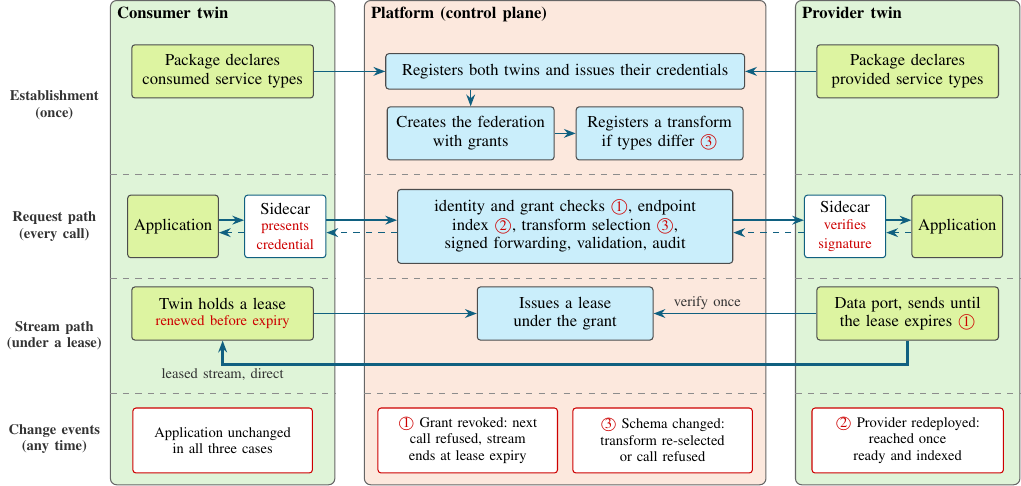}
\caption{\small Federation as one workflow. The columns are the consumer twin, the platform, and the provider twin, each twin with one sidecar, and the rows are the phases. Establishment registers the declarations, creates the federation with its grants, and registers a transform when types differ. On the request path every call is mediated through the platform (identity, grant, endpoint, transform, signed forwarding, validation, audit), with replies drawn dashed. On the stream path the consumer holds a lease and the stream flows directly from the provider's data port. The numbered change events mark where a revoked grant, a redeployed provider, and a changed schema take effect, and the consumer application is unchanged in all three. Colors and box styles are those of Fig.~\ref{fig:sys_all}.}
\label{fig:federation}
\end{figure*}

\textbf{Security, Trust \& Governance (STG)}:
STG, the policy point, defines the target governance model for operations across multiple owners. Its threat model names the assets to protect, namely DT services and data, resources, and the catalog and policy state. The threats are consumption without a grant, a twin impersonating another, privileges combined across the roles of one entity, tampering with the catalog or a binding, and eavesdropping on the backhaul. The design specifies a credential per twin held by its sidecar, a signature on every forwarded call made with a key derived for the provider and verified by its sidecar, a grant check on every request-path call, time-limited leases for direct streams whose expiry the provider enforces, an audit record of every call and refusal, and a network policy that confines application ports to the sidecar path. A production implementation would add a mature identity provider, policy engine, mutual transport authentication, and tamper-evident audit records.

\textbf{Service \& Knowledge Repository (SKR)}:
SKR, the repository, preserves reusable digital assets under STG-enforced access control.

\subsection{Platform Workflows}

\textbf{RO Registers Hardware Resource}:
After STG authenticates the request submitted via AAL, SAG forwards it to IRM, which validates and records metadata and makes the hardware available to CNO for scheduling.

\textbf{SP Deploys a Federated DT Application}:
The SP uploads the application package to SKR and issues a deployment request. After authorization, SFLM directs CNO, which selects hardware through IRM and instructs FRL to start the service with its sidecar.

\textbf{EU Accesses Federated DT Applications} (Fig.~\ref{fig:federation}):
An EU reaches a DT application through the access layer, and its twin calls other twins through the federation, whose workflow separates establishment from operation. Establishment records the twins' declarations, creates the federation with its grants, and registers a transform if the provider's and consumer's types differ. On the request path, the consumer's sidecar presents the twin's credential, and the platform checks the grant, resolves the provider's endpoint from a periodically refreshed index, selects the transform, forwards the call with the provider-specific signature, reshapes the reply, and records the call. On the stream path, which carries high-rate data, the consumer obtains a lease, a time-limited permission that the platform renews only while the grant holds, and connects directly to the provider's data port, which verifies the lease with the platform once and stops sending at expiry. A revoked grant is refused at the next request-path call and, because its lease is no longer renewed, ends a stream at lease expiry. A redeployed provider is reached once its new instance is ready and the index has refreshed, and a changed schema re-selects the transform or refuses the call.

\section{Platform Prototype Implementation and Proof-of-Concept Demonstration}

\begin{figure*}[t]
\centering
\includegraphics[width=0.857\textwidth]{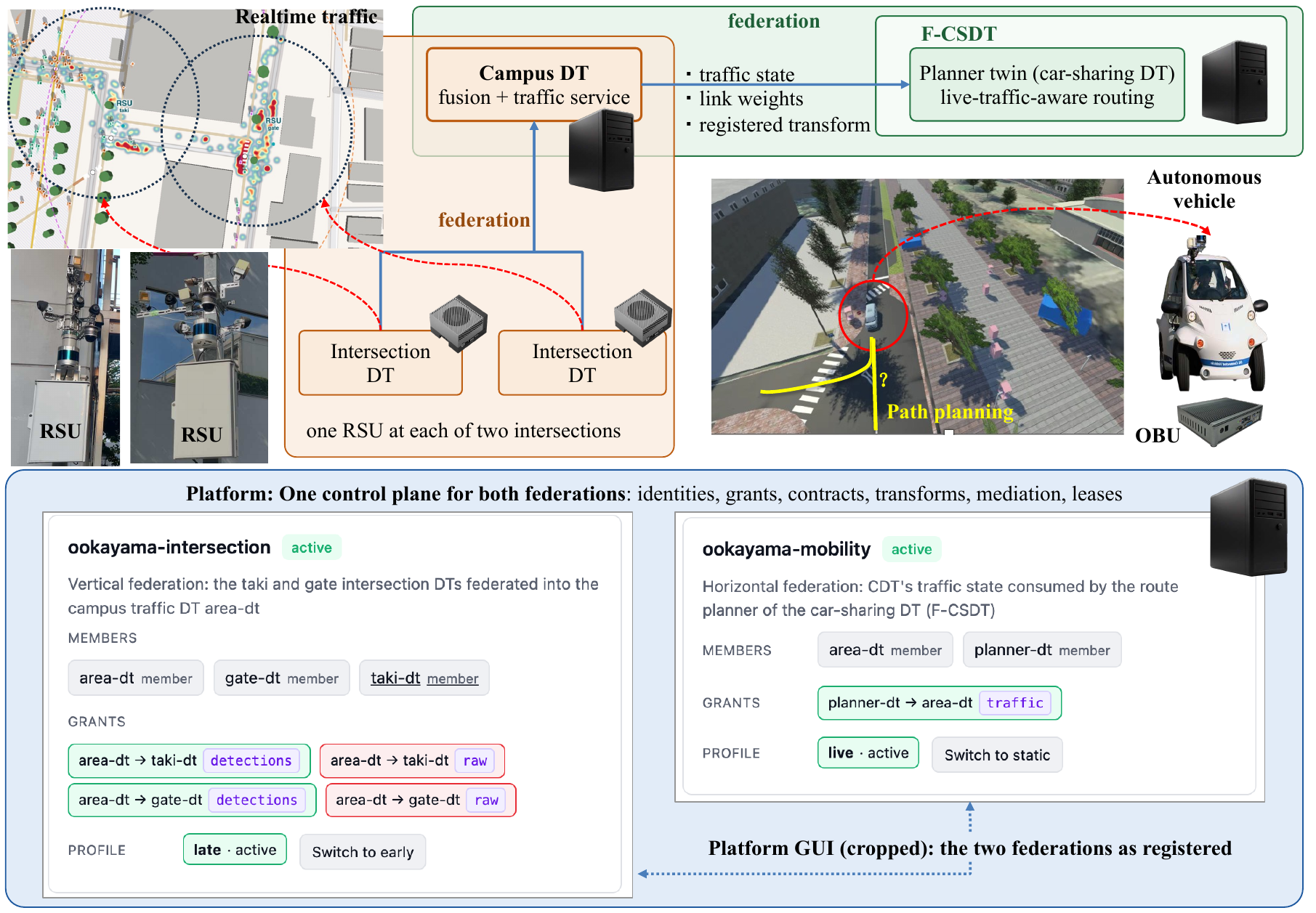}
\caption{\small Campus prototype showing composition and reuse on one control plane. Two intersection DTs, one per RSU, form the campus traffic DT (CDT) through vertical federation (orange region), and its traffic service is reused by the planner of CSDT through horizontal federation (green region), which forms F-CSDT. The map is CDT's real-time traffic view with the coverage of the two RSUs, and the photos show the two RSUs, each with its LiDAR, cameras, and edge box, and a shared CAV with its OBU. The device icons mark where the twins and the control plane are placed, on RSU edge servers and on the providers' and the platform's servers (Section~IV-A). The rendering is the car-sharing DT's view of the campus road network, and the two cards are the platform GUI's pages of the two federations, cropped to their members, grants, and active profile.}
\label{fig:field}
\end{figure*}

\subsection{Prototyping the IoFDT Platform}
\label{subsec:prototyping_core_modules}

The prototype runs one control-plane process over a lightweight Kubernetes cluster (k3s), every twin runs with its sidecar, every request-path call is mediated as in Section~III-D, and nothing is cached beyond the 2~s endpoint index. It implements the federation and security mechanisms that Section~III-C specifies, with 60~s leases, and leaves the production mechanisms named there outside the prototype. The campus trial of Section~IV-D ran on an earlier build of the same design. All other measurements come from the present build, deployed from the same scripts and packages on a second campus server (18 cores, 125~GB of memory, an NVIDIA RTX A6000). On that server, 4 machines emulated by CPU quotas stand for the two RSU edge servers, the monitoring provider's server, and the mobility provider's server, each registered as a resource through its own cluster agent, and the IDTs are fed by the live streams of the two RSUs. Placement and the sidecar path are real, and only the hardware is shared.

\subsection{Field Implementation and Deployment Setup}

Fig.~\ref{fig:field} shows the campus deployment. Two of the campus RSUs, at neighboring intersections, stream LiDAR point clouds at 20~Hz to one IDT each, which declares a typed \texttt{detections} service and a \texttt{raw} stream. CDT consumes both IDTs' detections at 20~Hz through the mediated path or, under the federation's second profile, their raw streams on the leased stream path, and declares a \texttt{traffic} service of type \texttt{traffic-state@1}, aggregated per link once per second. The planner twin, the traffic-consuming component of CSDT, declares that it consumes \texttt{traffic} as \texttt{link-weights@1}, and the registered transform maps links to graph edges and speeds to travel times with the fundamental-diagram model of \cite{cs1}. Its \texttt{route} service returns a shortest path on live weights and falls back to static weights when a call is refused or times out. All twins are registered as separate identities in the roles of the scenario.

Onboarding the planner took 44 declaration lines, 12 transform rules, and 45 adapter lines, and no platform code at binding time. A direct integration carries 24 lines of fetching and conversion in the consumer and none of the identity check, grant check, validation, and audit record of the mediated path. On either path, CDT gains 75 lines for the new traffic service. A second planner instance was bound with 2 configuration lines and no code. The vertical and the horizontal federation ran on the same control plane through the same mechanisms, and what distinguishes them is their declarations, their grants, and one registered transform.

\subsection{Platform Measurements}

\begin{table*}[!t]
\caption{\small Requirements, targets, and measured results, grouped by validation question. E1 to E7 name the measurements of Sections IV-C and IV-D: E1 cost against a direct API, E2 load, E3 governance and churn, E4 the campus trial, E5 and E6 the sensing-to-route chain and the terminal, E7 contract cases.}
\label{tab:req}
\centering
\small
\setlength{\tabcolsep}{5pt}
\begin{tabularx}{\textwidth}{@{}>{\raggedright\arraybackslash\hsize=0.78\hsize}X >{\raggedright\arraybackslash\hsize=0.78\hsize}X >{\raggedright\arraybackslash}p{0.95cm} >{\raggedright\arraybackslash\hsize=1.44\hsize}X >{\raggedright\arraybackslash}p{1.55cm}@{}}
\toprule
\textbf{Requirement} & \textbf{Target and source} & \textbf{Exp.} & \textbf{Measured} & \textbf{Met} \\
\midrule
\multicolumn{5}{@{}l}{\textit{Q1 feasibility}} \\
Both federation directions on one control plane & Two DT types in two provider roles, two IDTs, two federations & IV-B & Vertical and horizontal federations on one control plane, planner bound with no platform code change & yes \\
Heterogeneous hosting & Cloud, edge devices, OBUs & IV-D & DTs hosted on RSU edge servers, vehicle OBUs, and cloud servers in the campus trial & yes \\
Repeatable deployment & Same packages on a new host & IV-A & Measured deployment on a second campus server from the same scripts and packages & yes \\
\midrule
\multicolumn{5}{@{}l}{\textit{Q2 cost and scalability}} \\
Mediation cost & Median within 100~ms, one tenth of the route budget & E1 & +38~ms median (3.8\% of the route budget) & yes \\
Load & Nominal rate within budget, graceful at ten times & E2 & p99 83.5~ms at 10~req/s; closed-loop targets of 50 and 100 req/s saturate one process at 31 to 34~req/s with 0\% errors and p99 231~ms & at nominal \\
Revocation & Next call, stream at lease expiry & E3 & 13~ms median of five trials; stream 55~s (one trial) & yes \\
Refusal of unauthorized calls & All & E3 & 100\% without credential, 100\% wrong credential, 100\% after revocation (200 each) & yes \\
Catalog change, churn, recovery & Bounded lookup at 100 twins; provider back within seconds & E3 & lookup p95 11.7~ms at 100 twins under churn; calls refused for 1.8 to 2.5~s after a restart & yes \\
Contract handling & Pass, transform, refuse & E7 & All cases as specified; traffic transform 4.7~ms median & yes \\
\midrule
\multicolumn{5}{@{}l}{\textit{Q3 application value and conformance}} \\
Travel time (value of the live data) & Lower than static routing & E4 & 26.7\% (23.9 to 29.4\%), 20 and 19 rides & yes \\
Route request to delivered route & 1~s, one refresh period & E6 & round trip p99 216~ms on campus Wi-Fi, 138~ms wired (1000 each) & yes \\
Information age & At most 2~s, two periods & E5 & 0.5~s median, 1.03~s p99 & yes \\
\bottomrule
\end{tabularx}
\end{table*}

\begin{figure}[t]
\centering
\includegraphics{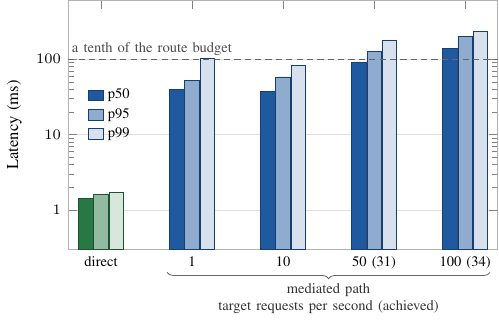}
\caption{\small Latency of the planner's traffic query on the direct and mediated paths (p50, p95, p99, logarithmic scale). The direct reference is the steady-state value measured at 5 requests per second. The mediated path is shown at each target request rate of the load test, and at the targets of 50 and 100 requests per second the single control-plane process is saturated and serves the rates given in parentheses. The dashed line marks 100~ms, a tenth of the route budget.}
\label{fig:results}
\end{figure}

Cost against a direct API. The planner fetched the 5930-byte traffic snapshot 1000 times over each of three paths, an in-process read, a direct HTTP call to the provider with the planner converting the type itself, and the mediated path, all timed in the consumer application. The mediated path took 39~ms at the median against 1.5~ms direct (Fig.~\ref{fig:results}) and 0.005~ms in process, so mediation adds 38~ms, 3.8\% of the route budget. Its mean of 45~ms divides into 20~ms of transport to the provider's sidecar and application, 5~ms of transform and validation, 4~ms of identity check, grant check, and bookkeeping, and 16~ms for the two sidecar hops with their queueing. In all 948 route requests for which the direct and the mediated path saw the same snapshot, the planner returned the same route, edge for edge and with the same travel time.

Behavior under change. In every case the consumer application was unchanged, and while a call was refused the planner served static routes. When the provider changed, an instance uninstalled and redeployed from its package (one trial) served its first call 5.4~s after the deployment call returned, and a rolling restart (three trials) refused calls for 1.8 to 2.5~s and reached steady service after 5.6~s. When authorization changed, the next call after a revoked grant was refused 13~ms after the commit at the median of five trials, re-granting restored calls within 50~ms, a member leaving and rejoining the federation was refused and served again within tens of milliseconds (three trials), and a client that never renewed a revoked stream was cut off at the expiry of its lease (Table~\ref{tab:req}). When the contract changed, a provider redeployed with a new type version was refused with the recorded reason until a transform for the new version was registered, and the first call then succeeded 19~ms later. All calls without a credential, with another twin's credential, or after revocation were refused.

Load. Clients that send the next request after receiving the reply targeted 1, 10, 50, 100 route requests per second for five minutes per level. At the nominal 10 requests per second the mediated path kept a median of 37.4~ms and a 99th percentile of 83.5~ms (control plane at 70\% of one core, 48\% before the test with the vertical federation's calls). At the targets of 50 and 100 requests per second, 3 and 5 such clients drove the single process to 100\% of one core, and it served 31 and 34 requests per second with every request answered, none falling back, and a 99th percentile of at most 231~ms, inside the route budget. Throughout, the IDTs and CDT kept their 20~Hz rates on the same host, so the same process also carried the vertical federation's 40 mediated calls per second.

Contract cases. Equal types passed through unchanged. The traffic-state transform cost 4.7~ms at the median and 11~ms at the 99th percentile, its output matched hand-computed reference records, and validation dropped one of two records in each of 3 malformed cases and none of 3 valid ones. A type with no registered transform was refused with a recorded reason, two candidate transforms were refused until the consumer named one, and the version upgrade above was served through the new transform once registered.

\subsection{Proof-of-Concept Trial and End-to-End Budget}

\begin{figure}[t]
\centering
\includegraphics[width=\linewidth]{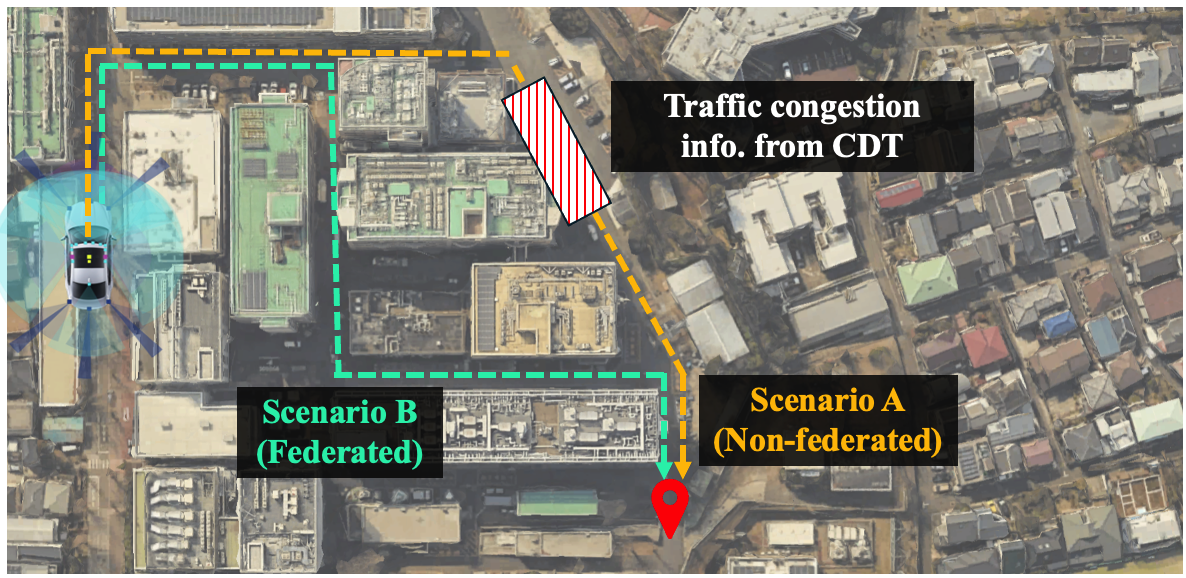}
\caption{\small Routes of the non-federated baseline (Scenario A) and the platform-federated case (Scenario B) in the campus trial. Scenario A follows the static shortest path into the congested segment, whereas Scenario B detours around it using live congestion information delivered from CDT through the platform.}
\label{fig:pocmap}
\end{figure}

\begin{figure}[t]
\centering
\subfloat[Campus traffic DT (CDT).]{\includegraphics[width=0.9\linewidth]{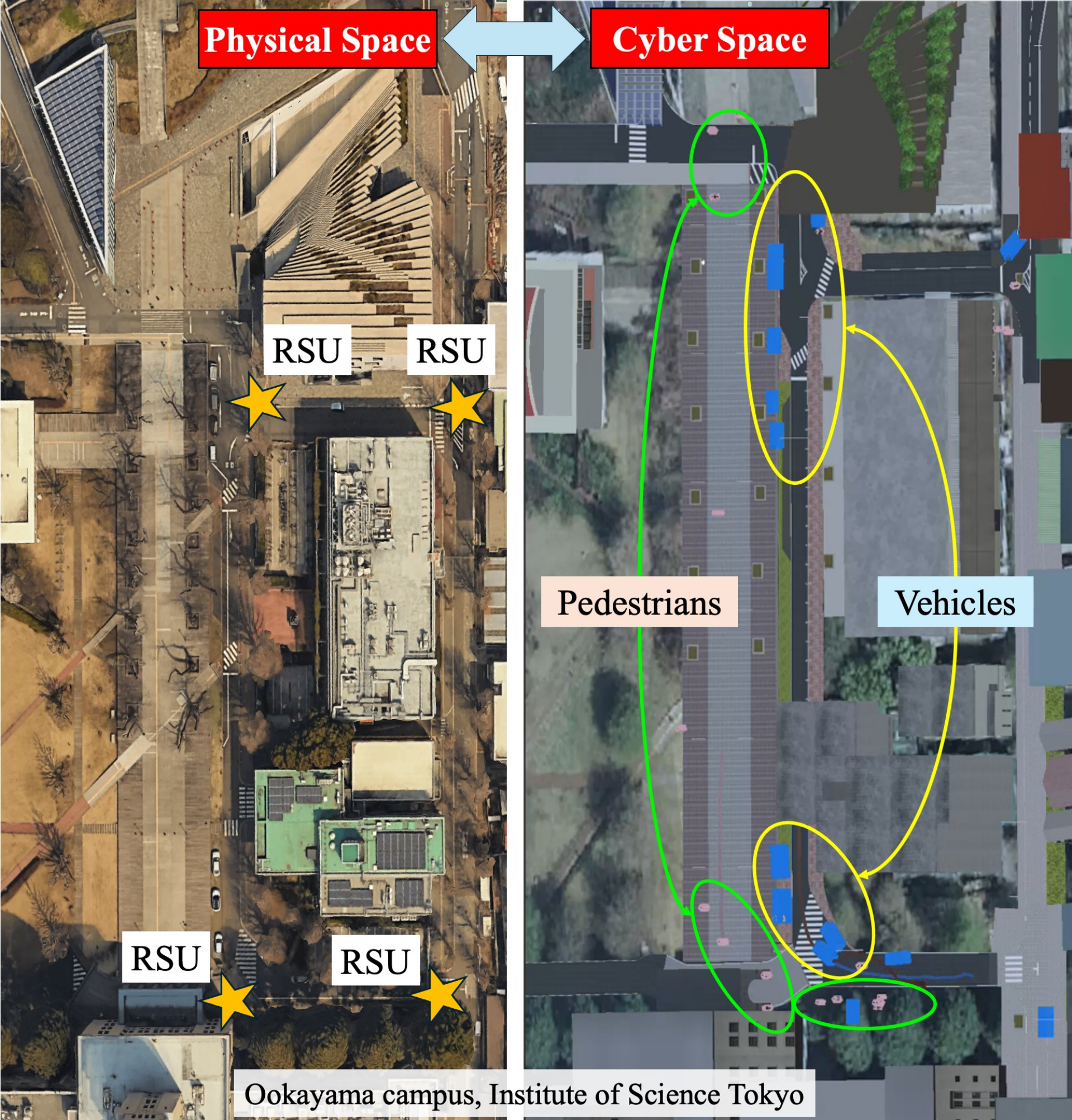}
\label{fig:dt1}}
\hfil
\subfloat[Car-sharing DT (CSDT).]{\includegraphics[width=0.9\linewidth]{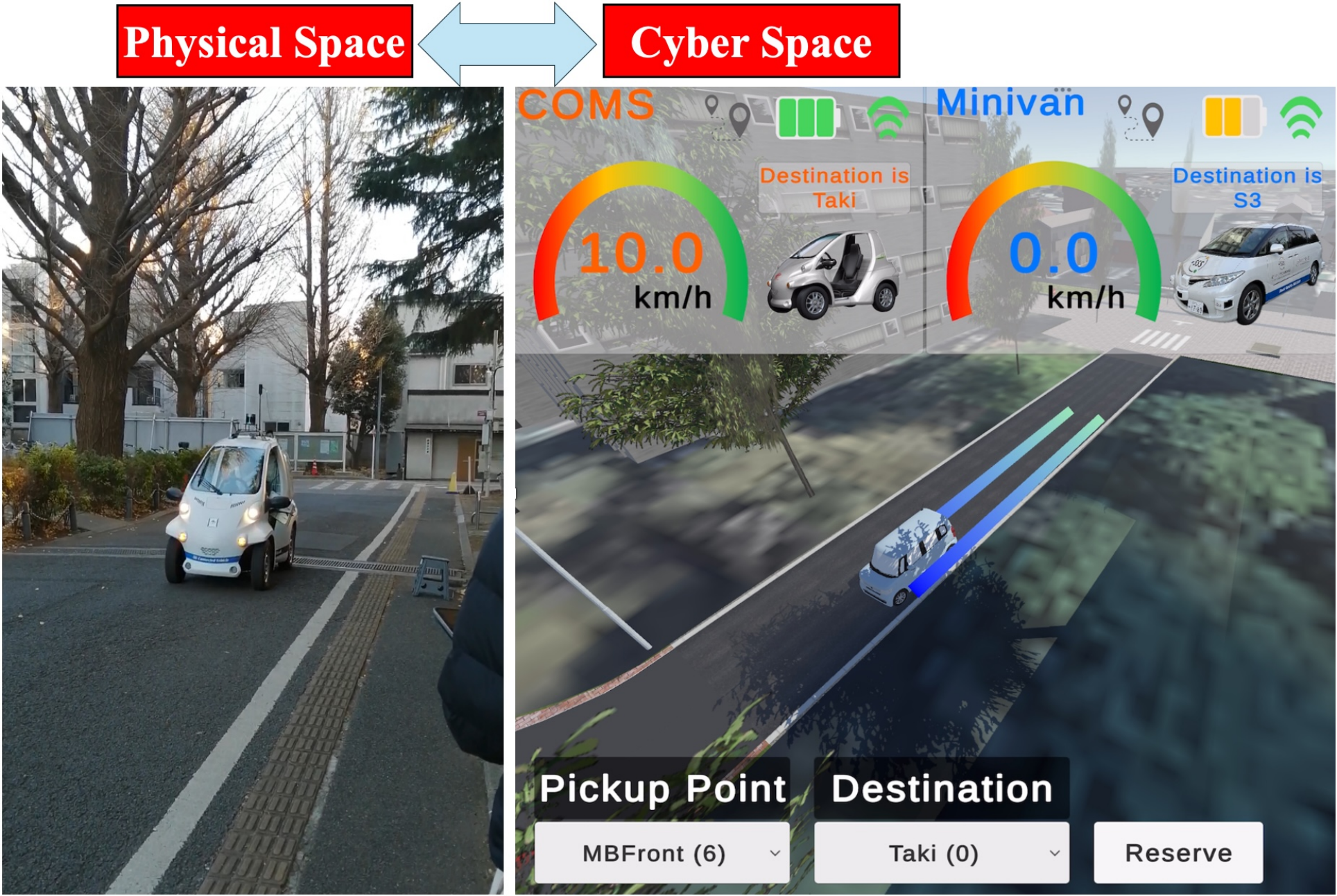}
\label{fig:dt2}}
\caption{\small The two standalone DT applications hosted on the platform in the campus trial, each mirroring its physical space into cyber space. (a) CDT reproduces campus-wide traffic in real time, tracking vehicles and pedestrians sensed by four campus RSUs. (b) CSDT manages the shared CAVs, showing live fleet status (speed, battery, connectivity, destination) together with the ride-reservation interface.}
\label{fig:dt_apps}
\end{figure}

\begin{figure}[t]
\centering
\includegraphics[width=\linewidth]{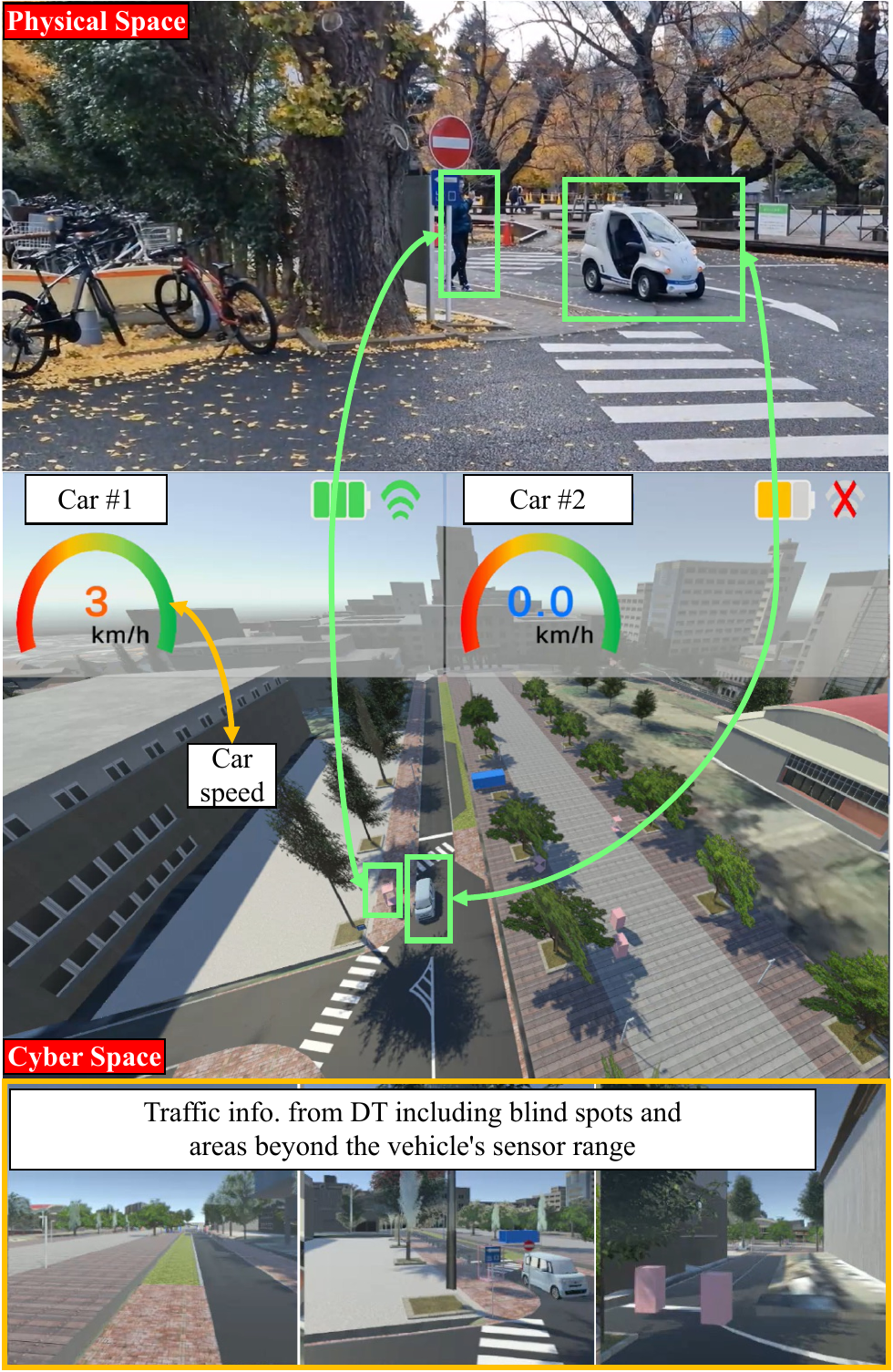}
\caption{\small Physical and cyber spaces in F-CSDT. Road users detected in the physical space are mirrored into the cyber space with live vehicle status, and the federated CDT supplies traffic information covering blind spots and areas beyond the vehicle's own sensor range.}
\label{fig:dt3}
\end{figure}

In Stage~I, IDTs deployed on RSU edge servers are federated into CDT. In Stage~II, CSDT is onboarded through the SP deployment workflow (Fig.~\ref{fig:dt_apps}). Stage~III activates federation into F-CSDT (Fig.~\ref{fig:dt3}). The trial comprised 20 completed rides in the baseline setting and 19 in the federated setting, outbound and return between the same two points, on the campus road network during the same test period \cite{cs1}. In the non-federated baseline (Scenario~A), the vehicle followed the conventional shortest path on a static map. In the platform-federated setting (Scenario~B), F-CSDT consumed CDT's live traffic service and re-routed around congestion (Fig.~\ref{fig:pocmap}). The mean travel time in the federated setting was 26.7\% lower than the static-map baseline, 146.4~s against 199.8~s, with a bootstrap 95\% interval from 23.9 to 29.4\% and standard deviations of 7.6 and 14.2~s under naturally varying traffic. This result measures what access to the live traffic state is worth to the planner. The mediated path returns the same routes as a direct call (Section~IV-C), so the platform delivers this gain in full and adds authorization, validation, and audit to every call for 38~ms.

End-to-end, a traffic snapshot carries its source timestamp through aggregation, the platform call, planning, and delivery. In the platform measurements, the IDTs report 61~ms from LiDAR frame to detection at the median, and the mediated fetch takes 43~ms. A route request from a terminal on the campus Wi-Fi was answered in 98~ms at the median and 216~ms at the 99th percentile, inside the 1~s budget. The traffic state behind a route was 0.5~s old at the median and 1.03~s at the 99th percentile, inside the 2~s limit. About 0.6~s pass from sensing to a route at the terminal, most of which is the wait within CDT's once-per-second refresh.

\subsection{Design Choices, Trade-Offs, and Lessons}

Three choices shaped the platform. First, contracts and transforms live in the platform rather than in applications. In exchange for declaration lines, a consumer that conforms to a contract is bound without a change to either application, and a type mismatch becomes a recorded refusal. A composite twin is to the platform just another provider, so federation recurses. CDT, itself the product of the vertical federation, serves the planner in the horizontal one under the same contracts, grants, and mediation as any single twin.

Second, the request path is mediated on every call while bulk data streams directly under a lease. Mediation costs an identity check and a sidecar hop per side, and in exchange every call is checked against the current grant, recorded, and reshaped by the current transform. Streams cannot pay a per-frame check, so a lease, enforced at the provider's data port, bounds how long a revoked stream continues. A grant answers whether a twin may call, and a credential per twin answers whether the caller is that twin.

Third, the orchestrator's API stays out of the request path. Resolving the endpoint through the cluster API on each call once put a 450 to 570~ms tail on one call in a hundred, and the 2~s index removed it at the price of a provider being stale for at most that interval.

For vehicular systems, a road operator can open or close its traffic state to a mobility service through a grant that takes effect at the next call, and a declared contract lets a further planner, a signal controller, or a fleet manager bind to the same service. Every call and every refusal is recorded, so the operator can show which service used its data and when.

\section{Conclusion}

This paper introduced a layered platform design for hosting heterogeneous DTs and federating their services across roles and owners, with federation semantics whose cost and behavior were measured. On campus it hosted the DTs of two providers, federated two intersection DTs vertically into CDT and CDT horizontally with a route planner, and ran the registration, deployment, and federation workflows. The resulting F-CSDT trial illustrates the application value of making one DT's complementary capability reusable by another, a 26.7\% lower mean travel time, and the platform measurements show that governing this reuse costs 38~ms per call, with a revoked grant refused at the next call. The design's domain independence was exercised within one domain, interoperability is configured through registered contracts, and one control-plane process serves about three times the campus load. Future work will scale the control plane to several worker processes over the same catalog, automate interoperability mechanisms, assess the design in other domains, such as a radio environment twin fed by roadside vehicle tracks, and support intermittently connected deployments through edge autonomy and asynchronous synchronization.


\begin{thebibliography}{14}

\bibitem{sv2}
H. Xu, J. Wu, Q. Pan, X. Guan, and M. Guizani, ``A survey on digital twin for industrial Internet of Things: Applications, technologies and tools,'' IEEE Commun. Surveys Tuts., vol. 25, no. 4, pp. 2569--2598, 4th Quart., 2023.

\bibitem{iofdt}
T. Yu, Z. Li, O. Hashash, K. Sakaguchi, W. Saad, and M. Debbah, ``Internet of federated digital twins: Connecting twins beyond borders for Society 5.0,'' IEEE Internet Things Mag., vol. 7, no. 5, pp. 64--71, Sep. 2024.

\bibitem{dtpf1}
F. Tao et al., ``makeTwin: A reference architecture for digital twin software platform,'' Chin. J. Aeronaut., vol. 37, no. 1, pp. 1--18, Jan. 2024.

\bibitem{dtpf2}
M. Rahim, W. Lalouani, E. Toubal, and L. Emokpae, ``A digital twin-based platform for medical cyber-physical systems,'' IEEE Access, vol. 12, pp. 174591--174607, 2024.

\bibitem{dtcross}
P. Vicat-Blanc, F. R. Golra, A. Beugnard, D. Lamy, T. Coupaye, and E. Abisset-Chavanne, ``A cross-domain functional software architecture model for industrial digital twins,'' Digital Twin, Art. no. 2675139, Jun. 2026, doi: 10.1080/27525783.2026.2675139.

\bibitem{iotpf1}
L. Babun, K. Denney, Z. B. Celik, P. McDaniel, and A. S. Uluagac, ``A survey on IoT platforms: Communication, security, and privacy perspectives,'' Comput. Netw., vol. 192, Art. no. 108040, Jun. 2021.

\bibitem{dtas1}
P. Talasila, C. Gomes, P. H. Mikkelsen, S. G. Arboleda, E. Kamburjan, and P. G. Larsen, ``Digital twin as a service (DTaaS): A platform for digital twin developers and users,'' in Proc. IEEE Smart World Congr. (SWC), Portsmouth, U.K., Aug. 2023, pp. 1--8.

\bibitem{fdtauto}
E. Calisesi, O. Kaya, A. Melis, and R. Girau, ``A federated architecture for digital twins in automotive: An integrated solution for vehicles, drivers and road environments,'' in Proc. Int. Conf. Inf. Technol. Social Good (GoodIT), Bremen, Germany, Sep. 2024, pp. 181--187.

\bibitem{cosrev}
A. Arsalan, T. Umer, K. Fang, and T. R. Gadekallu, ``Urban digital twins for sustainable smart cities: A systematic literature review of UAV-assisted MEC, federated intelligence, and semantic communications,'' Comput. Sci. Rev., vol. 62, Art. no. 101006, Nov. 2026.

\bibitem{access}
A. Arsalan, T. Umer, R. A. Rehman, and B.-S. Kim, ``Next-gen Internet of Drones: Federated learning and digital twin synergy for energy-efficient task allocation and seamless service migration,'' IEEE Access, vol. 13, pp. 64459--64472, 2025.

\bibitem{mnet}
A. Arsalan, T. Umer, R. A. Rehman, A. M. Abdelmoniem, and S. Mumtaz, ``Toward collaborative intelligence in digital twin-based federated deep reinforcement learning: Applications, case studies, and challenges,'' IEEE Netw., vol. 40, no. 4, pp. 119--125, Jul. 2026.

\bibitem{wk1}
K. Wang, K. Nonomura, Z. Li, T. Yu, K. Sakaguchi, O. Hashash, W. Saad, C. She, and Y. Li, ``Augmented intelligence in smart intersections: Local digital twins-assisted hybrid autonomous driving,'' IEEE Trans. Intell. Veh., early access, Oct. 2024, doi: 10.1109/TIV.2024.3485132.

\bibitem{etsi}
ETSI, ``Intelligent Transport Systems (ITS); Vehicular Communications; Basic Set of Applications; Definitions,'' ETSI TR 102 638 V1.1.1, Jun. 2009.

\bibitem{cs1}
K. Nonomura, K. Wang, Z. Li, T. Yu, and K. Sakaguchi, ``Digital twin-empowered cooperative autonomous car-sharing services: Proof-of-concept,'' in Proc. IEEE Intell. Veh. Symp. (IV), Cluj-Napoca, Romania, Jun. 2025, pp. 2402--2408.

\end{thebibliography}
\end{document}